\documentclass[conference]{IEEEtran}

\IEEEoverridecommandlockouts
\usepackage{cite}
\usepackage{amsmath,amssymb,amsfonts,amsthm}

\DeclareMathOperator*{\argmin}{argmin}
\usepackage{graphicx}
\usepackage{textcomp}
\usepackage{xcolor,soul,framed} 
\usepackage{mdwtab}
\usepackage{eqparbox}
\usepackage{array}
\usepackage[caption=false,font=normalsize,labelfont=sf,textfont=sf]{subfig}
\usepackage{textcomp}
\usepackage{stfloats}
\usepackage{url}
\usepackage{verbatim}
\usepackage{cite}
\usepackage{multirow}
\usepackage{indentfirst}
\usepackage{booktabs}
\usepackage{breqn}
\usepackage{bm}
\usepackage{makecell}
\usepackage[ruled]{algorithm2e}
\usepackage{url}
\usepackage{hyperref}
\usepackage{xcolor}
\usepackage[normalem]{ulem}

\def\BibTeX{{\rm B\kern-.05em{\sc i\kern-.025em b}\kern-.08em
T\kern-.1667em\lower.7ex\hbox{E}\kern-.125emX}}
\usepackage[ruled]{algorithm2e}
\usepackage{algpseudocode}
\newtheorem{theorem}{\textbf{Theorem}}

\newtheorem{proposition}[theorem]{\textbf{Proposition}}

\usepackage{url}
\usepackage{hyperref} 
\usepackage{xcolor}
\usepackage{float}

\hypersetup{
    colorlinks=true, 
    linkcolor=blue, 
    filecolor=black, 
    urlcolor=blue,
    citecolor=blue, 
    linkbordercolor={1 1 1}, 
    pdfborder={0 0 0} 
}
\graphicspath{ {./plots/} }
\begin{document}

 \title{A Fair Dynamic Distribution Grid Tariff}
\author{\IEEEauthorblockN{Alice Foster, Bolun Xu} 
\IEEEauthorblockA{\textit{Department of Earth and Environmental Engineering} \\
\textit{Columbia University} \\
\textit{New York, NY 10027, USA}\\
\{anf2146, bx2177\}@columbia.edu}
\vspace{-0.5cm}
\thanks{This work was partly supported by the National Science Foundation under award ECCS-2239046 and by Columbia School of Engineering and Applied Science Interdisciplinary Research Seed Funding. }
}

\maketitle

\begin{abstract}
We propose a bilevel conditional value at risk formulation to design an affordable dynamic tariff for electric utilities, incentivizing demand reduction without adding to consumers' energy burden. We contribute a computationally tractable numerical algorithm and a convex relaxation algorithm to solve the proposed tariff design problem by decomposing it into scenario-based simulations to account for nonlinear consumer response models. We simulate the proposed approaches on residential consumption data from the 2021 Norwegian iFlex experiment using scenarios generated with XGBoost. The numerical and convex relaxation algorithms perform similarly, with the numerical algorithm adhering better to the revenue bound in the deterministic case. Both strategies outperform a benchmark time-of-use tariff.
\end{abstract}

\section{Introduction}
Electricity demand in the United States has grown rapidly over the past decade, driven by data centers \cite{shehabi2024data}, electrification \cite{blonsky2019impacts}, and extreme temperatures \cite{guddanti2025temperatures}. Accommodating this growth can require expensive, long-lead-time grid infrastructure upgrades, the costs of which are ultimately shared among consumers. To limit these upgrades, utilities are turning to pricing tariffs that incentivize demand reduction during peak hours. Time-of-use (TOU) tariffs charge different prices in different periods of the day, but their schedules are typically set in advance and fixed for a season, so they cannot adapt to consumers’ actual response or to weather conditions \cite{joskow2012dynamic}. Utilities have therefore begun implementing dynamic tariffs that change daily to better reflect grid conditions.

Though dynamic tariffs can reduce peak demand more accurately via implicit demand response \cite{Einolander2024sensitivity}, they could increase the cost of electricity. Electricity demand is relatively inelastic and cannot be reduced indefinitely with higher prices~\cite{chen2025prudent}. For example, many consumers need to run air conditioning units during heat waves to stay comfortable and safe, despite price hikes. Moreover, low-income households may have less flexibility in responding to price signals~\cite{chen2026fair}. Thus dynamic grid tariffs may inflate residential electricity bills unfairly. 

Previous works have often addressed accuracy and affordability of dynamic tariffs separately. Demand forecasting is a fundamental step for dynamic tariff design and approaches include regression~\cite{taylor2010triple, amin2019analysis}, nonparametric kernel regression~\cite{logan2026nonparametric}, and deep learning~\cite{dong2025short}. Other works have focused on building fairness into deterministic dynamic tariffs~\cite{javed2019fairness}, \cite{desouza2023fairness}, and combining it with neural network demand prediction~\cite{aurangzeb2021fair}. 

We propose a framework to optimize dynamic tariffs for efficient demand reduction incentives while constraining total consumer payments. Our work makes the following contributions:
\begin{enumerate}
    \item \textbf{Accommodating Demand Shifting:} We reformulate a bilevel problem with demand shifting and use a conditional value at risk (CVaR) objective to ensure worst-case demand reduction effectiveness.
    \item \textbf{Constraining Revenue for Fairness:} We impose a revenue constraint to limit the tariff's impact on residential electricity bills. To solve the resulting non-convex problem, we introduce a convex relaxation algorithm and a numerical algorithm.
    \item \textbf{Validating Performance through Simulation:} We use four months of the iFlex Norwegian household consumption data~\cite{hofmann2023dataset} to generate demand scenarios and benchmark our proposed algorithms. 
\end{enumerate}
The remainder of the paper is organized as follows. Section~\ref{formulation} introduces the formulation, and Section~\ref{numerical_methods} establishes key properties of the problem, develops the tariff algorithms, and details the XGBoost-based scenario generation. Section~\ref{simulation} describes the Norway case study, and Section~\ref{conclusion} concludes the paper.


\section{Problem Formulation}\label{formulation}

We consider a public or regulated private utility whose service territory includes a set of electrified residential communities. The utility purchases energy via wholesale markets or long-term contracts and delivers energy to consumers on a distribution grid. A tariff recoups the costs of energy and grid upkeep. The utility may also make a profit, subject to regulations.

We model the tariff in two parts: energy price $\lambda$ and distribution price $\pi$. We treat energy price as exogenous and distribution price as a design variable. The demand flexibility model includes both reduction and shifting, where shifting refers to rescheduling electricity usage to hours with low prices. We model demand reduction with the generalized function $D(\pi + \lambda)$. $D$ is monotonically non-increasing and convex in the total price $\pi + \lambda$, i.e., $D' \leq 0$ and $D'' \geq 0$. $D_{s,t}$ denotes demand in hour $t$ and scenario $s$, with $D_t$ referring to demand in any given scenario. In addition to demand reduction, communities may exhibit shifting. Electric vehicle owners, for example, could respond to daytime peak prices by charging overnight. We treat total shifted demand $\bar{S}$ as a function of the distribution price $\pi$; in Section \ref{shift_sim}, we set $\bar{S}_s(\pi) = \sum_{t=1}^T (D_{s,t}(\lambda_t) - D_{s,t}(\pi_t + \lambda_t))$.

We decompose uncertainty of future demand into discrete scenarios. A CVaR formulation is compatible with scenario-based uncertainty and enables the utility to select a tariff according to its risk tolerance. The demand reduction problem with shifting takes the form of a bilevel leader-follower problem. In the lower level, consumers aim to reduce their electricity bill given a tariff. In the upper level, the utility accounts for demand shifting when minimizing worst-case peak demand.

\noindent\textbf{Upper level:}
\begin{subequations}\label{Shift_Formulation_UL}
\begin{align}
& \min\nolimits_{\pi_{t}\geq 0, M_s\geq 0,\alpha}\; \alpha + \tfrac{1}{N(1-\beta)} \textstyle\sum_{s=1}^{N} M_{s}
\label{UL_obj} \\
& \text{s.t.}\;\; M_{s} \ge \max_{t} (D_{s,t}(\pi_t + \lambda_t) + S_{s,t}) - \alpha
\label{M_def_UL} \\
& \phantom{\text{s.t.}\;\;} \tfrac{1}{N} \textstyle\sum_{s,t} \pi_{t} (D_{s,t}(\pi_t + \lambda_t) + S_{s,t}) \le R
\label{rev_cap_UL}
\end{align}
\end{subequations}
\noindent\textbf{Lower level:}
\begin{equation}\label{Shift_Formulation_LL}
\min\nolimits_{S_{s,t}\geq 0} \textstyle\sum_{t=1}^{T} (\pi_t + \lambda_t)S_{s,t} \quad \text{s.t.} \quad \sum_{t=1}^T S_{s,t} = \bar{S}_s(\pi)
\end{equation}
Distribution price $\pi_t$ generates an expected revenue of at most $R$, as expressed in \eqref{rev_cap_UL}. $T$ denotes the number of time steps $t$ in the planning horizon. $S_{s,t}$ is equal to demand shifted to time step $t$ in scenario $s$, and $\bar{S}_s(\pi)$ is total demand shifted in scenario $s$. The objective function of the upper-level problem, \eqref{UL_obj}, is the $\text{CVaR}_{\beta}$ of peak demand with $M_s$ as an epigraph variable, and the objective function of the lower-level problem, \eqref{Shift_Formulation_LL}, represents the community's average cost of shifted demand. We reformulate the bilevel problem as a single-level problem by imposing the lower-level KKT conditions as constraints on the upper level. Since the lower level is a linear program, these conditions are necessary and sufficient.

The KKT conditions of the lower-level problem are
\begin{equation}\label{KKT_LL}
\pi_t + \lambda_t - \mu_{s,t} - \nu_{s} = 0,\;\; \textstyle\sum_{t=1}^T S_{s,t} = \bar{S}_s,\;\; \mu_{s,t}S_{s,t} = 0
\end{equation}
\noindent with $\mu\ge0$ and $\nu$ denoting the dual variables. Constraining the upper-level problem with the lower-level KKT conditions, we obtain the \textbf{single-level} problem:
\begin{equation}\label{Shift_Reformulation}
F_{\text{shift}} = \min\nolimits_{\pi, \mu, \nu, S, M,\alpha} \eqref{UL_obj} \quad \text{s.t.} \quad \eqref{M_def_UL},\ \eqref{rev_cap_UL},\ \eqref{KKT_LL}
\end{equation}

\section{Methods}\label{numerical_methods}
We detail our process for designing an optimal tariff under a revenue cap. First, we state key properties of problem \eqref{Shift_Reformulation} that the solution approach builds on. Second, we describe how to solve the stochastic optimization problem. Because the problem is non-convex, we propose two solution algorithms: a convex relaxation technique compatible with typical solvers like SCIP, and a more precise numerical algorithm. Third, we present the XGBoost model of demand, the hyperparameter tuning process, and scenario generation.

\subsection{Preliminary Properties}\label{properties}
Before developing the algorithms, we state propositions on key properties: when the problem has the same solution with or without demand shifting, why the problem is non-convex, and how distribution prices affect revenue. Setting all shifted demand to $0$ in the upper-level problem gives the formulation without shifting:
\begin{equation}\label{CVaR_Formulation}
F_{\text{noshift}} = \min\nolimits_{\pi,\alpha,M} \eqref{UL_obj} \;\; \text{s.t.} \;\; \eqref{M_def_UL}, \eqref{rev_cap_UL}, \; S_{s,t}=0
\end{equation}
Let $r_t(\pi_t) = \frac{1}{N}\sum_{s} \pi_t D_{s,t}(\pi_t + \lambda_t)$ be the expected revenue in hour $t$, so that \eqref{rev_cap_UL} with $S_{s,t}=0$ reads $\sum_t r_t(\pi_t) \le R$, and let $a_t$, the $\pi_{t}$-intercept of this constraint, solve $r_t(a_t) = R$.

The following proposition asserts that solving the demand reduction problem with shifting is equivalent to solving the problem without shifting, provided a large enough difference between baseline peak demand and demand at the cheapest time step:

\begin{proposition}\label{Equivalence_Prop}
Let $t' = \argmin_t \lambda_t$ be unique, $\pi^{\text{ns}}$ solve the problem without demand shifting \eqref{CVaR_Formulation}, and $\tilde\pi$ equal $\pi^{\text{ns}}$ except $\tilde\pi_{t'}=0$. If $D_{s,t'}(\lambda_{t'}) + \bar{S}_{s}(\tilde{\pi}) \leq \max_{t\neq t'} D_{s,t}(\pi^{\text{ns}}_t + \lambda_t)$ $\forall s \in \{1,\dots,N\}$, then $\tilde\pi$ solves the problem with demand shifting, and $F_{\text{shift}} = F_{\text{noshift}}$.
\end{proposition}

\begin{proof}
The two problems share the objective \eqref{UL_obj}. (i) Since $\tilde\pi$ lowers revenue at $t'$ to zero, it satisfies \eqref{rev_cap_UL}. Demand at $t'$ rises to at most $D_{s,t'}(\lambda_{t'})$, which by assumption does not exceed $\max_{t\ne t'} D_{s,t}(\pi^{\text{ns}}_t+\lambda_t)$, so every scenario peak, and hence the objective, is unchanged: $\tilde\pi$ is also optimal for \eqref{CVaR_Formulation}. (ii) Under $\tilde\pi$, $t'$ is the unique cheapest hour since $\pi\ge0$, so the lower level gives $S_{s,t'} = \bar{S}_s(\tilde{\pi})$ and $S_{s,t\ne t'} = 0$. By assumption the peak is unchanged, and since $\tilde\pi_{t'}=0$ the shifted demand earns no revenue; hence $\tilde\pi$ is feasible for \eqref{Shift_Reformulation} with objective $F_{\text{noshift}}$. (iii) Conversely, for any $\pi$ feasible for \eqref{Shift_Reformulation}, $S_{s,t}\ge0$ implies that $\pi$ is feasible for \eqref{CVaR_Formulation} (lower revenue) with no larger scenario peaks, so $F_{\text{shift}} \ge F_{\text{noshift}}$. Combining (ii) and (iii), $F_{\text{shift}} = F_{\text{noshift}}$ and $\tilde\pi$ solves both problems.
\end{proof}

The following proposition demonstrates that the revenue constraint can render the problem non-convex, motivating our convex relaxation and numerical algorithms.

\begin{proposition}\label{NonConvex}
    The set defined by the revenue constraint (\ref{rev_cap_UL}) can be non-convex.
\end{proposition}

\begin{proof}
We consider a deterministic case with no shifting, setting $N=1$, $\bar{S} = 0$, and $T = 2$ with $\lambda_1=\lambda_2=\lambda>0$. We use a simplified version of Hofmann and Lindberg's demand model in \cite{Hofmann2021households}, $D(\pi + \lambda) = (\pi + \lambda)^E$ with $E \in (-1,0)$. The hourly revenue $r(\pi)=\pi(\pi+\lambda)^E$ satisfies $r''(\pi)=E(\pi+\lambda)^{E-2}\big((1+E)\pi+2\lambda\big)<0$, so $r$ is strictly concave with $r(0)=0$, and $r(a)=R$ for some $a>0$. Then $(a,0)$ and $(0,a)$ are feasible, but their midpoint gives $2r(a/2) > r(a) + r(0) = R$, violating \eqref{rev_cap_UL}.
\end{proof}

The next two propositions characterize the revenue constraint in \eqref{CVaR_Formulation}. The first ensures that revenue increases monotonically with the distribution price, and the second gives the constraint's convex hull.

\begin{proposition}\label{Monotonic_Increase}
$\pi_t D_t(\pi_t + \lambda_t)$ is monotonically non-decreasing in $\pi_t \in [0,a_t]$ if $2D_t(a_t + \lambda_t) \geq D_t(\lambda_t)$.
\end{proposition}

\begin{proof}
We first observe that if $2D_t(a_t + \lambda_t) \geq D_t(\lambda_t)$, $2D_t(\pi_t + \lambda_t) \geq D_t(\lambda_t)$ for $\pi_t \in [0,a_t]$, since $D$ is monotonically non-increasing in $\pi_t$. 
The first-order condition of convex functions gives $\frac{\partial D_t}{\partial \pi_t} \ge \frac{D_t(\pi_t + \lambda_t) - D_t(\lambda_t)}{\pi_t}$. This means that
$\frac{\partial(\pi_t D_t(\pi_t + \lambda_t))}{\partial\pi_t} \ge 2D_t(\pi_t + \lambda_t) - D_t(\lambda_t) \ge 0$
on $\pi_t \in [0,a_t]$. Thus $\pi_t D_t(\pi_t + \lambda_t)$ is monotonically non-decreasing.
\end{proof}

\begin{proposition}\label{ConvexHull}
If each $r_t$ is concave and increasing (as for the demand model in Proposition~\ref{NonConvex}), the convex hull of the set $\{\pi \ge 0: \sum_t r_t(\pi_t) \le R\}$ is the simplex $\sum_{t=1}^T \pi_t/a_t \le 1$, $\pi\ge0$.
\end{proposition}

\begin{proof}
By concavity, $r_t(\pi_t) \ge R\,\pi_t/a_t$ on $[0,a_t]$, so every feasible $\pi$ satisfies $\sum_t \pi_t/a_t \le 1$; since the intercepts $a_t\mathbf{e}_t$ and the origin are feasible, this simplex is exactly the convex hull of the feasible set.
\end{proof}

\subsection{Solution Algorithms}\label{tariff_algos}
The tariff algorithms take demand scenarios as input and solve the CVaR problem, allocating distribution prices to achieve maximum peak demand reduction in worst-case scenarios. Under the condition of Proposition~\ref{Equivalence_Prop}, both algorithms solve the no-shift problem \eqref{CVaR_Formulation} in place of \eqref{Shift_Reformulation}. Since \eqref{CVaR_Formulation} is non-convex (Proposition~\ref{NonConvex}), we present two strategies for solving it. Both algorithms rely on $r_t$ being non-decreasing on $[0,a_t]$ $\forall t \in \{1,\dots,T\}$, which Proposition~\ref{Monotonic_Increase} guarantees under its condition.

\textbf{Convex Relaxation}
We define a halfspace containing the $\pi_t$-intercepts, $\sigma_1 = (a_1, 0, \dots, 0), \dots, \sigma_T = (0, 0, \dots, a_T)$, of \eqref{rev_cap_UL}. The algorithm solves for $a_t$ numerically by gradually increasing $a_t$ until $r_t(a_t) = R$; by Proposition~\ref{Monotonic_Increase} this search is well defined. By Proposition~\ref{ConvexHull}, replacing the revenue constraint with this hyperplane makes the problem convex. The relaxation is therefore exact at the intercepts and slightly overshoots the revenue bound elsewhere.

\begin{algorithm}
\caption{Convex Relaxation}\label{alg:convex_over}
\SetAlgoLined
\SetAlgoNoEnd
\KwIn{$\lambda$, $T$, $N$, $R$, $\beta$, $\Delta \pi$}
\KwOut{$\pi^*$}
Initialize $a_t \leftarrow 0$ $\forall t$\;
\For{$t \in \{1,\dots,T\}$}{\lWhile{$\frac{1}{N} \sum_{s} a_{t} D_{s,t}(a_t + \lambda_t) \leq R$}{$a_t \leftarrow a_t + \Delta \pi$}}
The hyperplane $\sum_{t} b_{t}\pi_{t}=c$ through the intercepts $\sigma_t = a_t\mathbf{e}_t$ gives $b_{t}=c/a_{t}$, i.e.,
\refstepcounter{equation}\label{rev_cap_stoch_over}$\sum_{t=1}^T \pi_{t}/a_{t} \le 1$ \hfill(\theequation)\;
Solve \eqref{CVaR_Formulation}, replacing the revenue constraint with \eqref{rev_cap_stoch_over}.
\end{algorithm}

\textbf{Numerical Algorithm} We design a numerical algorithm that simulates the effect of small increases in $\pi_t$ on the objective function, $F(\pi_{t};\alpha, M) = \text{CVaR}_{\beta}$. Each step iterates over $t \in \{1,\dots, T\}$, adds a small value $\Delta \pi$ to $\pi_t$, and computes and stores the new objective value $F(\pi_{t} + \Delta \pi;\alpha, M)$. The algorithm selects $t^*$ with the lowest $\text{CVaR}_{\beta}$ and adds $\Delta \pi$ to $\pi_{t^*}$. As $\Delta \pi \rightarrow 0$, $[F(\pi_{t} + \Delta \pi;\alpha, M) - F(\pi_{t};\alpha, M)]/\Delta \pi \rightarrow \partial F(\pi_{t};\alpha, M)/\partial \pi_t$, per the definition of a derivative. Therefore for very small $\Delta \pi$, the algorithm selects $t$ with the gradient of greatest magnitude in the objective function. To keep each step efficient, $\alpha$ is fixed at the $\beta$-quantile of the baseline scenario peaks rather than optimized. Since \eqref{UL_obj} is minimized over $\alpha$, the computed value is an upper bound on $\text{CVaR}_{\beta}$, tight when $\alpha$ equals the $\beta$-quantile of the tariffed peaks. Since $a_t$ is the maximum possible $\pi_t$ value applied, Proposition~\ref{Monotonic_Increase} ensures that the left-hand side of the revenue constraint, $\sum_t r_t(\pi_t)$, increases with every algorithm step, so the stopping rule is well defined.

\begin{algorithm}
\caption{Numerical Algorithm}\label{alg:numerical}
\SetAlgoLined
\SetAlgoNoEnd
\KwIn{$\lambda$, $T$, $N$, $R$, $\beta$, $\Delta \pi$, $\text{CDF}_{\text{peak}}$}
\KwOut{$\pi^*$}
Initialize $\pi_t \leftarrow 0$, $\text{CVaR}_t \leftarrow 0$ $\forall t$; $\alpha \leftarrow \text{CDF}_{\text{peak}}^{-1}(\beta)$\;
\While{$\frac{1}{N} \sum_{s=1}^N \sum_{t=1}^T \pi_{t} D_{s,t}(\pi_t + \lambda_t) \leq R$}{
    \For{$t \in \{1,\dots,T\}$}{
        $D_s^{\text{peak}} \leftarrow \max_{u} D_{s,u}(\pi_u + \Delta\pi\,\mathbb{1}_{u=t} + \lambda_u)$\;
        $\text{CVaR}_t \leftarrow \alpha + \frac{1}{N(1-\beta)} \sum_{s=1}^{N} \max(D_s^{\text{peak}} - \alpha, 0)$\;
        }
    $t^* \leftarrow \argmin_t \text{CVaR}_t$; \ $\pi_{t^*} \leftarrow \pi_{t^*} + \Delta \pi$\;
    }
\end{algorithm}

The numerical and convex relaxation strategies can also be combined: after Algorithm \ref{alg:convex_over} finds $a_t$, Algorithm \ref{alg:numerical} is run with the revenue inequality in the while statement replaced by the approximated revenue inequality, $\sum_{t=1}^T \pi_{t}/a_{t} \leq 1$.

\subsection{XGBoost-Based Scenario Generation}\label{uncertainty_methods}
Problem \eqref{Shift_Reformulation} requires the demand response function $D_{s,t}(\cdot)$ in each of $N$ equally weighted scenarios. We construct the scenarios in two steps: first, we forecast the baseline demand profile with XGBoost, and second, we sample historical forecast errors to form scenarios around the baseline. Let $D^{0}_t$ denote the baseline demand in hour $t$ of the operating day, i.e., demand with no distribution price ($\pi_t=0$). We forecast $\hat{D}^{0}_t = f(\mathbf{x}_t)$ using a gradient-boosted tree regressor (XGBoost) trained on historical hourly demand. $\mathbf{x}_t$ collects features available day-ahead: calendar features (sine and cosine of hour of day and day of week), temperature (hourly and 24-hour rolling average), and energy price.

We then generate scenario baselines to characterize forecast uncertainty empirically. Over $V$ validation days preceding the operating day, we record daily residual profiles $e_{i,t} = D^{\text{hist}}_{i,t} - \hat{D}^{0}_{i,t}$, $t \in \{1,\dots,T\}$, $i \in \{1,\dots,V\}$. Each scenario $s$ adds a residual profile to the forecast, giving $N=V$ scenarios:
\begin{equation}\label{scenario_def}
D^{0}_{s,t} = \hat{D}^{0}_t + e_{s,t}, \quad s \in \{1,\dots,N\}.
\end{equation}
Since the objective depends on daily peak demand, we use whole-day residual profiles to preserve the intraday correlation of forecast errors. Each scenario has probability $1/N$, matching the equal weights in \eqref{UL_obj} and \eqref{rev_cap_UL}.

Scenario baselines anchor the demand response function at zero distribution price, $D_{s,t}(\lambda_t) = D^{0}_{s,t}$, and the demand response model (Section~\ref{simulation}) gives $D_{s,t}(\pi_t+\lambda_t)$ for $\pi_t>0$. These functions enter the peak constraint \eqref{M_def_UL} and the revenue constraint \eqref{rev_cap_UL}, and their peaks $\max_t D^{0}_{s,t}$ form the empirical distribution $\text{CDF}_{\text{peak}}$ that sets $\alpha$ in Algorithm~\ref{alg:numerical}. 

\section{Simulation and Results}\label{simulation}

We simulate the algorithms on iFlex data \cite{hofmann2023dataset} from December 2020–March 2021. The experiment involved 3746 highly electrified Norwegian households grouped into 16 communities. Treatment households received rewards based on five different price profiles, each with maximum prices ranging from 2 to 30 NOK/kWh. We assume tariffs elicit the same behavior as rewards. All demand and revenue results are average household values in a community unless otherwise stated. We use a simplified form of the demand response model in \cite{Hofmann2021households} that satisfies the conditions in Propositions \ref{Monotonic_Increase} and \ref{ConvexHull}:
\begin{equation}\label{demand_model}
D_{s,t}(\pi_t+\lambda_t) = D^{0}_{s,t}\left(\frac{\pi_t+\lambda_t}{\lambda_t} \right)^E
\end{equation}
\noindent where elasticity $E=-0.0292$ \cite{hofmann2024evidence}, $D^{0}_{s,t}$ is baseline demand when $\pi_t=0$, and $\lambda_t$ is historical day-ahead price provided by European Network of Transmission System Operators for Electricity (ENTSO-E)\footnote{\url{https://transparency.entsoe.eu/}}, collected and available online \footnote{\url{https://github.com/graphy3/fair_dynamic_distribution_grid_tariff}}. We include demand data from both treatment and control households, reconstructing baseline demand for treatment groups. Realized temperatures from iFlex replace temperature forecasts.

We test our algorithms on March 16–25, 2021, using a revenue bound of 12 NOK per household and day. For each test date, we use the preceding week to build scenarios as described in Section~\ref{uncertainty_methods}. We select the XGBoost feature set and hyperparameters (number of trees, maximum tree depth, learning rate, minimum child weight, row and column subsampling ratios, and L1 and L2 regularization) by grid search on February 27–March 8, 2021, and rank by MAE. We solve the convex relaxation problem formulated in Section~\ref{tariff_algos} with SCIP in cvxpy, on a 10-core Apple M4 processor. Two models serve as benchmarks: perfect foresight, which optimizes realized demand instead of predictions, and time-of-use, which applies a fixed price between 8 am and 8 pm. 

\subsection{Deterministic Case Study}\label{deterministic_sim}

\begin{figure}[ht]
    \centering
\includegraphics[width=0.95\columnwidth]{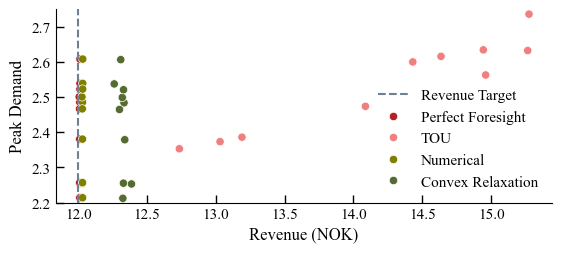}
    \caption{Peak demand vs. revenue of the average household, grouped by date and averaged over all communities. Algorithms are applied to historical demand profiles.}
    \label{fig:Pareto_Deterministic}
\end{figure}

Simulating algorithms on real demand profiles makes the problem deterministic, allowing us to directly compare the methods. We first present results averaged over all communities. In the deterministic case, the numerical solution is equivalent to perfect foresight and achieves the same peak demand (2.21–2.61 kWh) and revenue (12.0 NOK). Convex relaxation produces similar peak demand at higher revenues (12.3–12.4 NOK). The TOU benchmark performs the worst, with peak demand ranging from 2.35–2.74 kWh and revenues well exceeding the bound at 12.7–15.3 NOK. Fig.~\ref{fig:Pareto_Deterministic} compares our algorithms with the benchmarks in terms of peak demand achieved versus revenue.

\begin{figure}[ht]
    \centering
\includegraphics[width=0.95\columnwidth]{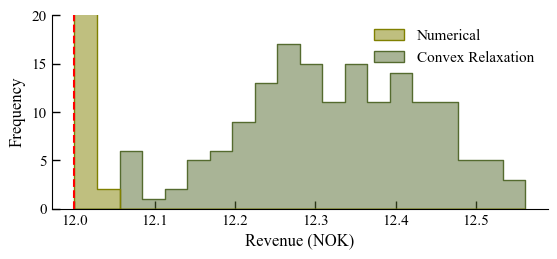}
    \caption{Histogram of revenue from an average household in the deterministic case, with one count per community and date.}
    \label{fig:revenue_histogram_deterministic}
\end{figure}

Regret measures the difference between peak demand under our algorithms and under perfect foresight. Since the numerical algorithm simulates the perfect foresight benchmark, the two produce identical results in the deterministic case. The convex relaxation algorithm achieves very slightly negative, normally distributed regret values. Fig.~\ref{fig:revenue_histogram_deterministic} shows the distribution of revenue results, demonstrating the convex relaxation algorithm's overshooting behavior.

\subsection{Scenario-Based Uncertainty Case Study}\label{scenario_sim}

The best XGBoost model gives an MAE of 0.15 kWh (MAPE of 6.55\%) on February 27–March 8, 2021. We evaluate our algorithms on seven XGBoost-based demand scenarios and a no-shift demand response model, as the convex relaxation algorithm requires demand to be a convex function of $\pi$.

\begin{figure}[ht]
    \centering
\includegraphics[width=0.95\columnwidth]{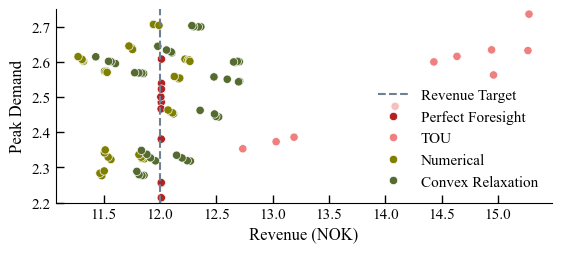}
        \caption{Peak demand vs. revenue of the average household, grouped by $\beta \in \{\frac{3}{7},\dots,\frac{6}{7}\}$ and date and averaged over all communities. Algorithms applied to demand scenarios.}
    \label{fig:pareto_scenario}
\end{figure}

\begin{figure}[ht]
    \centering
\includegraphics[width=0.95\columnwidth]{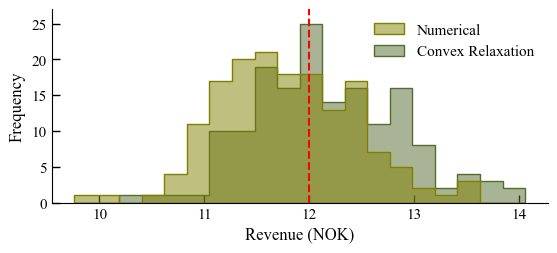}
        \caption{Histogram of revenue from an average household, with one count per community and date, in the scenario-based uncertainty case $(\beta = \frac{4}{7})$.}
    \label{fig:revenue_histogram_scenario}
\end{figure}

\begin{figure}[ht]
    \centering
\includegraphics[width=0.95\columnwidth]{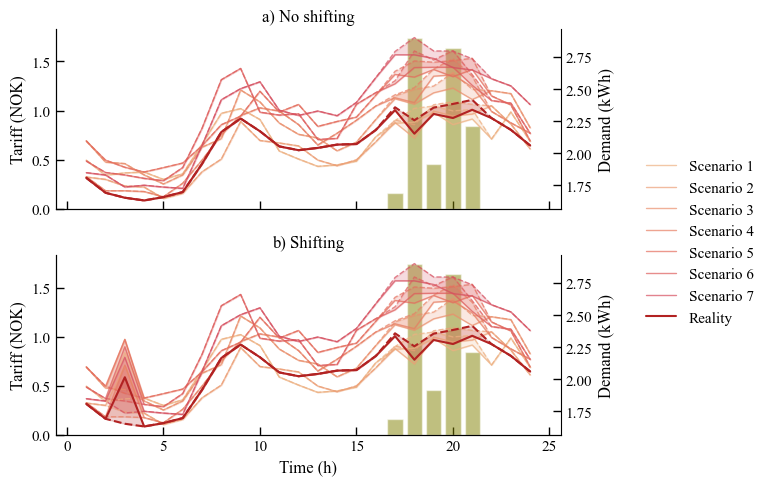}
    \caption{Example of average household demand in a Bergen community on March 25, 2021, without (a) and with (b) shifting. Dashed lines represent baseline demand. Solid lines represent demand after distribution prices are applied using the numerical algorithm $(\beta = \frac{4}{7})$.}
    \label{fig:Peak_Shaving_Greedy}
\end{figure}

Fig.~\ref{fig:pareto_scenario} compares our algorithms with the benchmarks. With the introduction of uncertainty, the convex relaxation algorithm achieves similar peak demand to the numerical algorithm (2.28–2.70 kWh) and remains near the revenue limit on average (12.1 NOK). The outer convex hull approximation counteracts positive demand prediction bias, which keeps its revenue centered around the bound (Fig.~\ref{fig:revenue_histogram_scenario}) and its regret slightly lower than the numerical algorithm's (median of 0.07 vs. 0.08 kWh for an average household with $\beta = \frac{4}{7}$). For Figs. \ref{fig:revenue_histogram_deterministic}–\ref{fig:Peak_Shaving_Greedy}, we also set $\beta$ to $\frac{4}{7}$ to capture a range of worst-case scenarios.
Fig.~\ref{fig:Peak_Shaving_Greedy} illustrates the optimal tariff solution on March 25, 2021 in a Bergen group. We simulate reduced demand profiles using (\ref{demand_model}) without (a) and with (b) shifting. The figure includes the real demand profile (``reality") and demand scenarios 1–7. In this example, distribution prices concentrate between 5 and 8 pm.

\subsection{Demand Shifting Case Study}\label{shift_sim}
In Fig. \ref{fig:Peak_Shaving_Greedy} b), we simulate demand shifting by setting $\bar{S}_s = \sum_{t=1}^T (D_{s,t}(\lambda_t) - D_{s,t}(\pi_t + \lambda_t))$. Households move all shifted demand to the cheapest hour $t'$, creating local scenario peaks of 2.10–2.31 kWh vs. global scenario peaks of 2.35–2.77 kWh. The condition in Proposition \ref{Equivalence_Prop} is therefore satisfied, ensuring the tariff with shifting is equal to the tariff without shifting. Concentrating shifted demand at $t'$ produces a worst-case local peak, since households would realistically shift demand to multiple time steps. A modified version of Algorithm \ref{alg:numerical} solves the problem with shifting by adding demand reduced by each $\Delta \pi$ to the cheapest hour. The convex relaxation algorithm does not accept the demand function with shifting when Proposition \ref{Equivalence_Prop} is satisfied, as discussed in Section \ref{scenario_sim}.
 
\section{Conclusion}\label{conclusion}
This work contributes a stochastic optimization framework for demand reduction. We employ an XGBoost model to generate day-ahead demand scenarios and formulate a bilevel problem to design an optimal tariff. The problem can simplify to a single-level, no-shifting version solved by convex relaxation and numerical algorithms. Both methods outperform a TOU tariff, with the numerical approach achieving the same demand reduction at lower revenues in the deterministic case. The numerical algorithm accommodates demand models with shifting, whereas off-the-shelf solvers used in the convex relaxation algorithm can solve the no-shifting version but cannot handle demand response models with shifting. Our solution can help utilities mitigate strain on the distribution grid during peak hours without unfairly raising residential electricity bills. Future work will involve improving peak demand forecasting and considering more complex demand shifting behaviors.

\bibliographystyle{IEEEtran}
\bibliography{IEEEabrv,PS}

\end{document}